\documentclass[11pt]{article}

\usepackage{amsmath, amssymb, amsthm, booktabs}
\usepackage[margin=1in]{geometry}
\usepackage[authoryear,round]{natbib}
\usepackage[hidelinks]{hyperref}
\usepackage{tikz}
\usetikzlibrary{arrows.meta}

\newtheorem{proposition}{Proposition}
\newtheorem{corollary}{Corollary}
\theoremstyle{definition}
\newtheorem{definition}{Definition}
\newtheorem{remark}{Remark}

\title{Same Gini, Same Income Gaps, Different Inequality}
\author{%
Lidia Ceriani\thanks{Department of Economics, University of Verona, Via Cantarane 24, 37129 Verona, Italy. Email: \texttt{lidia.ceriani@univr.it}. ORCID: \href{https://orcid.org/0000-0002-0372-6072}{0000-0002-0372-6072}.}
}
\date{December 2026}

\begin{document}
\maketitle

\begin{abstract}
\noindent Two income distributions can have the same Gini coefficient and identical pairwise income gaps, yet differ in inequality according to transfer-sensitive measures. Changing the metric underlying the Gini breaks the tie. Incomes are divided by a threshold and mapped onto a circle, with gaps measured along it. This note shows that, under suitable rank conditions, a regressive transfer among lower incomes offset by a progressive transfer of equal size and rank span among higher incomes leaves the conventional Gini unchanged but strictly increases the resulting circular Gini. On non-negative incomes, this holds at every threshold.
\end{abstract}



\section{Introduction}\label{sec:intro}

The two four-person distributions
\begin{equation}\label{eq:pair}
y^{P} = (2,\,3,\,6,\,9), \qquad y^{Q} = (1,\,4,\,7,\,8)
\end{equation}
have the same mean, the same Gini coefficient of $0.300$, the same variance, and the same multiset of all six pairwise income differences, $\{1,3,3,4,6,7\}$. They are not the same distribution: $y^{Q}$ is obtained from $y^{P}$ by moving one unit from the poorest individual to the second poorest and one unit from the richest to the second richest, a regressive transfer at the bottom offset by a progressive transfer of the same size at the top. Their Lorenz curves cross. By Kolm's principle of diminishing transfers \citep{kolm_1976b} the second distribution is the more unequal, because the regressive transfer takes place among lower incomes than the progressive one; transfer-sensitive measures \citep{shorrocks_foster_1987} register this, and the Atkinson index does so at every positive value of its aversion parameter. The Gini coefficient does not, and neither does any symmetric measure that reads the distribution only through its pairwise monetary gaps, while measures that weight the upper tail rank the pair the other way. The pair sits where the standard measures part company, and the Gini is the one that declines to take sides \citep{aaberge_2009}.

The neutrality is exact and general, and it follows from the linearity of the Gini's rank weights: the Gini coefficient is invariant to every rank-preserving composite transfer that pairs a regressive and a progressive transfer of equal size and equal rank span, wherever in the distribution they occur, which Proposition~\ref{prop:gini} records as the benchmark. The contribution of the note is that the neutrality does not survive a nonlinear, threshold-calibrated transformation of the income scale: a Gini-type measure that reads each income on such a scale takes the transfer-sensitive side of the disagreement whenever the donor of the regressive transfer is at or below the median rank and the recipient of the progressive one is at or above it, and does so at every value of the threshold (Proposition~\ref{prop:circular}). The measure is the circular Gini of \citet{ceriani_2026}: incomes are scaled by the threshold, mapped onto a circle by stereographic projection, and inequality is the Gini mean difference computed in that space, with the Gini's own rank weights, normalised by the geometry's supremum. Because the map is defined on the whole real line, the index remains defined when the comparison involves negative incomes. Every distribution that is not symmetric about its mean has a mirror image with the same mean, the same gaps and the same Gini (Remark~\ref{rem:reflection}), and the mirror image of an income distribution contains a negative income whenever the largest income exceeds twice the mean; on negative incomes the Atkinson indices, the mean logarithmic deviation and the Theil index are undefined.

\section{The circular Gini}\label{sec:index}

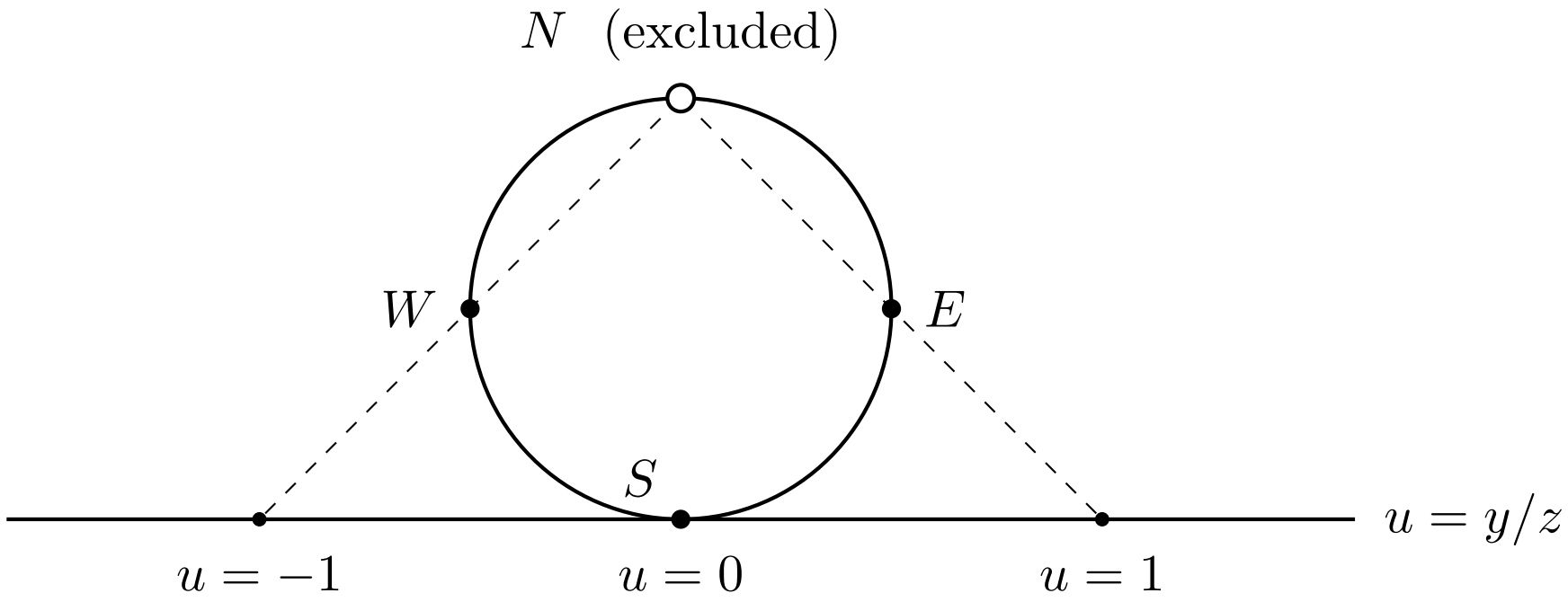
\begin{figure}[t]
\centering
\begin{tikzpicture}[>=Latex, scale=1.0]
\pgfmathsetmacro{\R}{1.55}
\coordinate (O) at (0,0);
\coordinate (N) at (0,\R);
\coordinate (S) at (0,-\R);
\coordinate (E) at (\R,0);
\coordinate (W) at (-\R,0);
\draw[thick] (-3.2*\R,-\R) -- (3.2*\R,-\R) node[right=2pt] {$u=y/z$};
\draw[thick] (O) circle (\R);
\draw[dashed] (N) -- (2*\R,-\R);
\draw[dashed] (N) -- (-2*\R,-\R);
\fill (E) circle (2pt);  \node[right=3pt] at (E) {$E$};
\fill (W) circle (2pt);  \node[left=3pt]  at (W) {$W$};
\fill (S) circle (2pt);  \node[above left=1pt] at (S) {$S$};
\draw[fill=white, thick] (N) circle (2.8pt);
\node[above=4pt] at (N) {$N$ \ (excluded)};
\fill (2*\R,-\R)  circle (1.5pt); \node[below=4pt] at (2*\R,-\R)  {$u=1$};
\fill (-2*\R,-\R) circle (1.5pt); \node[below=4pt] at (-2*\R,-\R) {$u=-1$};
\node[below=4pt] at (0,-\R) {$u=0$};
\end{tikzpicture}
\caption{Stereographic representation of threshold-scaled income $u=y/z$. Projecting from $N$ maps the income line onto the circle: $u=0$ to the South pole $S$, $u=\pm1$ (that is, $y=\pm z$) to $E$ and $W$, and $u\to\pm\infty$ to $N$, which no real income attains and which is therefore excluded. Distance is arc length on the resulting punctured circle.}
\label{fig:proj}
\end{figure}

Let $y\in\mathbb{R}^n$ and let $z>0$ be an institutional threshold, a poverty line or analogous benchmark. Scale income by the threshold, $u_i=y_i/z$, and map the scaled income line onto the unit circle by stereographic projection from the North pole $N$ (Figure~\ref{fig:proj}). The angular coordinate, measured from the South pole, is
\begin{equation}\label{eq:theta}
\theta_i \;=\; 2\arctan(y_i/z) \;\in\; (-\pi,\pi).
\end{equation}

The North pole is the image of no real income, so the welfare space is the punctured circle, on which $\theta$ is a one-to-one global coordinate and the distance between two incomes is arc length along the unique arc avoiding $N$, $d(y_i,y_j)=|\theta_i-\theta_j|\in[0,2\pi)$.

\begin{definition}[Circular Gini]\label{def:gs}
\begin{equation}\label{eq:gs}
G_S(y,z) \;=\; \frac{1}{\pi n^2}\sum_{i,j} d(y_i,y_j) \;=\; \frac{2}{\pi n^2}\sum_{r=1}^{n}(2r-n-1)\,\theta_{(r)},
\end{equation}
where $\theta_{(1)}\le\dots\le\theta_{(n)}$ are the ordered welfare positions and the second form is the usual rank-weight identity.
\end{definition}

The normalisation $\pi$ is the supremum of the average pairwise distance over all populations, so $G_S\in[0,1)$, with $G_S=0$ if and only if all incomes coincide. Because \eqref{eq:theta} depends on income only through $y/z$, the index is jointly scale-invariant, $G_S(\lambda y,\lambda z)=G_S(y,z)$; it is defined for positive, zero and negative incomes by the same formula, and no mean appears in it. The only further property used below is the sensitivity of the welfare position to income,
\begin{equation}\label{eq:sens}
\theta'(y) \;=\; \frac{2z}{z^2+y^2},
\end{equation}
which is strictly decreasing in $y$ on $[0,\infty)$ and strictly increasing on $(-\infty,0]$, for every $z>0$. Scaling by the threshold is by itself inert, since any measure that is scale-invariant in income ignores it; what gives $z$ purchase is the nonlinear map \eqref{eq:theta}, whose sensitivity depends on where $y$ sits relative to $z$.

\section{Composite transfers}\label{sec:result}

Order the incomes as $y_{(1)}\le\dots\le y_{(n)}$ and fix ranks $r<r+k\le s<s+k\le n$. A \emph{composite transfer of size $\delta>0$ and span $k$} takes $\delta$ from the individual at rank $r$ and gives it to the individual at rank $r+k$ (a regressive transfer), and takes $\delta$ from the individual at rank $s+k$ and gives it to the individual at rank $s$ (a progressive transfer of the same size). It is \emph{rank-preserving} if the resulting vector $y'$ has the same ordering. The pair \eqref{eq:pair} is the case $n=4$, $r=1$, $s=3$, $k=\delta=1$.

\begin{proposition}[Gini invariance]\label{prop:gini}
Every rank-preserving composite transfer of equal span leaves the mean, the absolute Gini and, when the mean is not zero, the Gini coefficient unchanged.
\end{proposition}

\begin{proof}
The mean is unchanged because the two transfers each conserve income. The Gini mean difference is $n^{-2}\sum_{i,j}|y_i-y_j| = 2n^{-2}\sum_r w_r\,y_{(r)}$ with rank weights $w_r=2r-n-1$, and under a rank-preserving transfer the weights attach to the same individuals. The change is therefore $2n^{-2}\delta\,(-w_r+w_{r+k}+w_s-w_{s+k}) = 2n^{-2}\delta\,(2k-2k)=0$.
\end{proof}

The two transfers cancel exactly however far apart they take place: this is the precise sense in which the Gini is blind to the location of a gap, and it is what \citet{shorrocks_foster_1987} describe as its failure of transfer sensitivity.

\begin{proposition}[Circular ranking]\label{prop:circular}
Let $y$ and $y'$ be non-negative, and let the composite transfer be rank-preserving with $2r\le n+1$ and $2s\ge n+1$: the donor of the regressive transfer is at or below the median rank and the recipient of the progressive transfer is at or above it. Then, for every $z>0$,
\[
G_S(y',z) \;>\; G_S(y,z).
\]
\end{proposition}

\begin{proof}
Move the transfer continuously, $t\in[0,\delta]$. Each moving income travels monotonically between its initial and final value, so the ordering and non-negativity that hold at both ends hold at every $t$. Differentiating the rank-weight form of \eqref{eq:gs} and writing $w_{r+k}=w_r+2k$, $w_{s+k}=w_s+2k$,
\[
\begin{aligned}
\frac{\pi n^2}{2}\,\frac{d G_S}{dt}
\;=\;& 2k\bigl[\theta'(y_{(r+k)})-\theta'(y_{(s+k)})\bigr]
\;+\; w_r\bigl[\theta'(y_{(r+k)})-\theta'(y_{(r)})\bigr]\\
&+\; w_s\bigl[\theta'(y_{(s)})-\theta'(y_{(s+k)})\bigr],
\end{aligned}
\]
where every income is evaluated along the path. By \eqref{eq:sens}, $\theta'$ is strictly decreasing on $[0,\infty)$. The first bracket is therefore strictly positive, because rank preservation requires $y_{(r+k)}<y_{(s+k)}$ for $t\in[0,\delta)$ (rank $r+k$ gains and rank $s+k$ loses); the second is non-positive and is multiplied by $w_r\le 0$; the third is non-negative and is multiplied by $w_s\ge 0$. The derivative is strictly positive for every $t\in[0,\delta)$ (at $t=\delta$ a tie created by the transfer can make it vanish), and integrating over $[0,\delta]$ gives the claim.
\end{proof}

The argument applies to any differentiable, increasing scale whose derivative is strictly decreasing on the non-negative half-line, when pairwise distances are aggregated with a fixed positive normalisation. The circular specification adds a bounded index with a constant normalisation, a threshold with a fixed meaning on the scale, and the extension to all real incomes, where the sensitivity reverses.

\begin{corollary}\label{cor:pair}
For the pair \eqref{eq:pair}, $G_S(y^{Q},z)>G_S(y^{P},z)$ for every $z>0$.
\end{corollary}

The separation is positive throughout but not uniform in the threshold: it is largest near $z\approx1.28$, where the threshold sits among the lowest incomes, and tends to zero as $z\to0$ and as $z\to\infty$. At $z=5$, the common mean, $G_S(y^P,5)=0.190$ and $G_S(y^Q,5)=0.216$. Table~\ref{tab:measures} places the circular ranking beside the standard measures.

\begin{table}[!htb]
\centering
\small
\begin{tabular}{lccl}
\toprule
Measure & $y^{P}$ & $y^{Q}$ & More unequal \\
\midrule
Gini coefficient & 0.300 & 0.300 & neither \\
Absolute Gini & 1.500 & 1.500 & neither \\
Variance & 7.500 & 7.500 & neither \\
Atkinson, $\varepsilon=0.5$ / $1$ / $2$ & 0.076 / 0.151 / 0.280 & 0.102 / 0.226 / 0.473 & $y^{Q}$ \\
Generalised entropy, $\alpha=0$ / $1$ & 0.164 / 0.151 & 0.257 / 0.181 & $y^{Q}$ \\
Generalised entropy, $\alpha=2$ / $3$ & 0.150 / 0.160 & 0.150 / 0.140 & neither / $y^{P}$ \\
Single-parameter Gini, $\nu=1.5$ / $3$ & 0.183 / 0.431 & 0.173 / 0.469 & $y^{P}$ / $y^{Q}$ \\
Gini coefficient of $\log y$ & 0.225 & 0.314 & $y^{Q}$ \\
Circular Gini, $z=1$ / $5$ / $20$ & 0.097 / 0.190 / 0.088 & 0.166 / 0.216 / 0.090 & $y^{Q}$, at every $z$ \\
\bottomrule
\end{tabular}
\caption{Standard inequality measures on the pair \eqref{eq:pair}. Generalised-entropy indices follow \citet{shorrocks_1980}; single-parameter Ginis follow \citet{donaldson_weymark_1980}.}
\label{tab:measures}
\end{table}

\begin{remark}[Reflection]\label{rem:reflection}
The pair \eqref{eq:pair} is a reflection about the common mean: $y^{Q}=2\bar y\mathbf{1}-y^{P}$ up to permutation. Reflection preserves the mean and the multiset of absolute pairwise differences, and hence the Gini coefficient and every measure that depends only on these. Each profile that is not symmetric about its mean therefore has a distinct mirror image with the same mean and the same Gini, and, when the mean is positive, the two Lorenz curves cross unless they coincide. The mirror image contains a negative income whenever $\max_i y_i > 2\bar y$, so ranking a distribution against its mirror image requires a measure defined at negative incomes.
\end{remark}

\section{Discussion}\label{sec:disc}

The mechanism is visible in \eqref{eq:sens}. A gap of given monetary width spans a longer arc the closer it sits to the origin, so a regressive transfer among low incomes widens welfare distances by more than the progressive transfer among high incomes narrows them, and the linear rank weights, which cancel the two transfers exactly when gaps are monetary, no longer do so once each gap is read on the welfare scale. The threshold does not set the direction on non-negative data, which \eqref{eq:sens} fixes for every $z$; it sets how much the location of a gap matters. At both ends of the threshold range the circular Gini reproduces the Gini's blindness: as $z\to\infty$, $z\,G_S$ converges to a multiple of the absolute Gini, and as $z\to0$ the index depends only on the signs of incomes, so for the strictly positive pair \eqref{eq:pair}, and for any composite transfer that creates no zero income, the two profiles tie in both limits.

On signed data the direction can itself depend on the threshold. The profile $(-3,1,2,8)$ and its reflection $(-4,2,3,7)$ share a mean of $2$ and a Gini coefficient of $1.06$, above one because of the negative income; the circular Gini ranks the first as more unequal for $z$ below about $1.0$ and the second above it, since on the negative half-line the sensitivity \eqref{eq:sens} is increasing. For such data the natural object to report is the profile $z\mapsto G_S(y,z)$, and the crossing point is the threshold at which the ranking reverses.

With threshold calibration, the index is invariant only when income and threshold are rescaled together. It satisfies the transfer principle in welfare positions; in money it satisfies the principle for transfers across the median rank but not for transfers confined to one side of it, where a progressive transfer can raise the index, so it is not Lorenz-consistent in income space \citep[Proposition~5]{ceriani_2026}; Proposition~\ref{prop:circular} covers only composite transfers under the stated rank restrictions. The Atkinson family, whose utility functions have constant relative inequality aversion, yields indices that are invariant to a rescaling of incomes. A welfare metric calibrated to an external standard $z$ lacks that invariance; under the assumptions of Proposition~\ref{prop:circular} it yields a ranking that holds at every value of the threshold, and it remains defined on signed incomes, where, as the example above shows, the ranking can depend on the threshold. The general transfer properties of $G_S$, its characterisation, inference, and its behaviour on income and wealth microdata with negative observations are developed in \citet{ceriani_2026}.

\end{document}